\documentclass[11pt]{myaiaa-tc}

\usepackage{amsmath,amsfonts,amssymb,theorem}
\usepackage{epsfig,cite,subfigure,comment,graphicx}
\usepackage{colortbl}

\usepackage{float}

\newcommand{\pp}[2]{\frac{\partial #1}{\partial #2}}
\newcommand{\dd}[2]{\frac{d #1}{d #2}}

\newcommand{\flux}{\widehat}

\newcommand{\be}{\begin{eqnarray}}
\newcommand{\ee}{\end{eqnarray}}
\newcommand{\ben}{\begin{eqnarray*}}
\newcommand{\een}{\end{eqnarray*}}
\newcommand{\bi}{\begin{itemize}}
\newcommand{\ei}{\end{itemize}}
\newcommand{\mbf}{\mathbf}
\newcommand{\sbf}[1]{\boldsymbol{#1}}

\newcommand{\Eqn}[1]{Eqn.~\ref{#1}}

\newcommand{\mbfv}[1]{\vec{\mathbf{#1}}}
\newcommand{\uG}{\mathcal{G}}
\newcommand{\iuG}{\mathcal{G}^{-1}}

\DeclareGraphicsExtensions{.pdf}
\graphicspath{{figs/}}
 \usepackage{graphicx}
  \usepackage{epstopdf}
  \usepackage{amsmath}

\title{Output Error Control Using $r$-Adaptation}

\author{
Kaihua Ding\thanks{Graduate Research Assistant, AIAA Member} \ and \
Krzysztof J.~Fidkowski\thanks{Associate Professor, AIAA Senior
Member} \
\\
\emph{\small Department of Aerospace Engineering, University of
Michigan, Ann Arbor, MI 48109}\\
}

\usepackage{url}
\begin{document}

\maketitle
\begingroup
\renewcommand{\thefootnote}{}
\footnotetext{Author manuscript of AIAA Paper 2017-4111. Copyright \copyright{} 2017 by the American Institute of Aeronautics and Astronautics, Inc. All rights reserved. Published version: \url{https://doi.org/10.2514/6.2017-4111}.}
\endgroup

{\abstract 

We present an output-based adaptive error control strategy based on
unsteady $r$-adaptation, i.e. mesh motion, for the discontinuous
Galerkin finite element method.  The method uses a discrete unsteady
adjoint to compute an error estimate in a scalar output of interest.
Localized to space-time elements, this estimate yields an error
indicator that identifies regions in space and time where refinement
is required to reduce the output error.  Rather than employing
standard $h$ or $p$ refinement techniques, we adapt the mesh
by moving its nodes.  This allows elements to grow or shrink without
increasing the degrees of freedom.  The mesh motion is
performed using analytical contraction/expansion functions and node-interpolated motion driven by a spring analogy in an
arbitrary Lagrangian-Eulerian framework, and we demonstrate the
ability of such motion to reduce output error in scalar
advection-diffusion problems. %

}

\section{Introduction}
\label{s:Introduction}

The purpose of mesh adaptation is to reduce numerical errors inherent
in simulation.  The error in consistent and stable numerical methods
depends on the mesh size, $h$, which can refer to a measure of the
size of elements or the spacing between nodes, and on the
approximation order, $p$, which can refer to the order of polynomials
in a finite-element method or to the order of a finite-difference scheme.  To
reduce the error, we must decrease $h$ and/or increase $p$, and this
gives rise to what we call standard $h$~\cite{Venditti_Darmofal_2003,
  Fidkowski_Oliver_Lu_Darmofal_2005, Hartmann_2006_Shocks}, 
$p$~\cite{Kast_Ceze_Fidkowski_2012, Szabo_1986, Lu_2005, Hartmann_Held_Leicht_2011}, or
$hp$~\cite{ Houston_Suli_2001, Wang_Mavriplis_2009,
  Burgess_Mavriplis_2011, Ceze_Fidkowski_2012, Woopen_etal_2014}
refinement strategies.

Numerous techniques exist for adapting the size of a mesh.  These
include hanging-node refinement~\cite{Bey_Oden_1996, Rannacher_2001,
  Ceze_Fidkowski_2010}, local mesh
operations~\cite{Buscaglia_Dari_1997, Wood_Kleb_1999, Park_2002}, and
global re-meshing~\cite{Fidkowski_Darmofal_JCP_2007, Yano_2012}.  All
of these techniques have the capability to increase resolution in some
areas and to decrease the resolution in other areas, so that the total
number of degrees of freedom can grow, shrink, or remain the same.  A
related adaptation technique, that is more restricted, but relatively
underutilized, is $r$ adaptation~\cite{Capon_Jimack_1996,
  Bank_Smith_1997, Ding_Fidkowski_Roe_2016_SciTech, r_adaptation_McRae, r_adaptation_Zegeling, r_adaptation_Beckett} , in which the nodes of the mesh undergo motion in
order to redistribute the resolution to areas that need it the most.  The
total number of degrees of freedom remains constant, and hence $r$
adaptation is limited in the maximum possible error reduction that it
can achieve.  However, when coupled with $h$ and/or $p$ refinement,
the combined strategy yields a flexible and efficient means for reducing
the output error.

In steady-state calculations, $r$ adaptation is expected to produce
final meshes that are similar to other $h$-refinement mechanics, when
the number of degrees of freedom is held constant.  For example, if
global re-meshing is available, there may be no incentive to use $r$
refinement, except possibly to reduce the cost of mesh
re-generation.  However, in unsteady calculations, $r$ adaptation
presents a distinct advantage in its ability to dynamically and
smoothly track important features without abrupt refinement changes
(e.g. sudden element split) and without error-prone inter-grid
solution transfers.  As long as the mesh motion is smooth, solution
techniques on deformable domains/meshes can be applied without the
need for solution interpolation or projection.

In this paper, we use an arbitrary Lagrangian-Eulerian
framework~\cite{Persson_Bonet_Peraire_2009, Kast_Fidkowski_2013} in
order to solve a system of unsteady equations on a deforming mesh.
Our mesh motion takes two forms: 1) mesh motion governed by analytical mapping functions
between the reference and physical space that cause the mesh to either
contract or dilate in regions where mesh resolution is needed or not,
respectively; 2) mesh motion directed by a spring analogy that indicates where resolutions is needed or not, with the motion's degrees-of-freedom equals to the number of nodes that can be moved. The finite-element discretization is applied on the
static reference domain, so that the error reduction arises from the
fact that the size of the mapped elements, in physical space, changes
in time.

An error indicator is required to drive the $r$ adaptation.  This
indicator must provide information about where and when the error is
largest.  In a node/slab-based time marching scheme, this translates
to localization of the error to spatial elements and time slabs or
nodes.  For robust error control of scalar outputs, we use an unsteady
adjoint-weighted residual~\cite{Fidkowski_Luo_2011}, where the
discrete adjoint equations are solved after the primal solution
through a reverse time marching procedure.  

The remainder of this paper is organized as follows.
Section~\ref{s:Discretization} presents the primal discretization
using the discontinuous Galerkin finite-element method and reviews the arbitrary Lagrangian-Eulerian framework. Section~\ref{s:MeshMotion} introduce two mesh motion algorithms, 1) analytic function based mesh motion and 2) mesh motion based on interpolation of node data.
Section~\ref{s:ErrEstAdapt} presents the adjoint-based error estimation
and mesh adaptation strategies.  Section~\ref{s:Results} shows
preliminary results, and Section~\ref{s:Conclusions} discusses
conclusions.

\section{Discretization and Mesh Motion}
\label{s:Discretization}
\subsection{Discretization}

We apply the discontinuous-Galerkin (DG) finite-element method to 
conservation laws of the form
\be
\label{e:PDE:DG}
\pp{\mbf{u}}{t} + \nabla \cdot \mbfv{H} (\mbf{u}, \nabla \mbf{u}) &=& \mbf{0},
\quad
\mbf{u}(\vec{x}, 0) = \mbf{u}_0(\vec{x}), 
\quad
(\vec{x}, t) \in \Omega \otimes [0,T],
\ee
where $\mbf{u}(\vec{x}, t) \in \mathbb{R}^s$ is the state vector,
$\mbf{u}_0(\vec{x})$ is the initial condition, and $\mbfv{H} =
\mbfv{F}(\mbf{u}) + \mbfv{G}(\mbf{u}, \nabla \mbf{u})$ is the total
flux consisting of inviscid ($\mbfv{F}$) and viscous ($\mbfv{G}$)
contributions.  Boundary conditions are specified on $\partial \Omega$
in the form of knowledge of components of the state or the flux.  The
$i^{\textrm{th}}$ spatial component of the viscous flux is linear in
$\nabla \mbf{u}$, $\mbf{G}_i = -\mbf{K}_{ij} \partial \mbf{u}_j$
(summation implied on $j \in 1 \ldots \dim$), where $\mbf{K}_{ij}$ is
the $(i,j)$ component of the viscous diffusivity tensor.

Denote by $T_h$ the set of $N_e$ elements in a non-overlapping
tessellation of the domain $\Omega$.  In DG, the state is approximated
by polynomials on each element, with no continuity constraints imposed
on the approximations on adjacent elements. $\mbf{u}_h \in
\sbf{\mathcal{V}}_h = [\mathcal{V}_h]^s$, where
\ben
\mathcal{V}_h &=&
\left\{ u \in L_2(\Omega) : u|_{\Omega_e} \in \mathcal{P}^{p} \, \,
\forall \Omega_e \in T_h \right\},
\een
and $\mathcal{P}^{p}$ denotes polynomials of order $p$ on an element
$\Omega_e$.

We obtain the weak form of \Eqn{e:PDE:DG} by multiplying the PDE by
test functions $\mbf{w}_h \in \sbf{\mathcal{V}}_h$ and integrating by
parts to couple elements via fluxes.  These consist of Roe's
approximate Riemann solver~\cite{Roe_1981} for $\flux{\mbf{F}}$, and
the second form of Bassi and Rebay (BR2)~\cite{Bassi_Rebay_2000} for
the viscous flux, $\flux{\mbf{G}}$.  Choosing a basis for the
trial/test spaces turns the weak form into a nonlinear system of
ordinary differential equations,
\be
\label{e:unsteady:DG}
\mbf{M} \dd{\mbf{U}}{t} + \mbf{R}(\mbf{U}) &=& \mbf{0},
\ee
where $\mbf{U}$ and $\mbf{R}$ are the discrete state and residual
vectors, respectively, and $\mbf{M}$ is the spatial mass matrix.  We
solve this system using an implicit time marching method, presently
DG-in-time, with a preconditioned Newton-GMRES solver at each
time step.

\subsection{Arbitrary Lagrangian-Eulerian Framework}

In an arbitrary Lagrangian-Eulerian (ALE) method, the mesh can move at
a velocity different from that of the flow, which is useful for
modeling problems in which objects move or deform.  In the present
case, we are not specifically concerned with deforming domains, and
instead use the motion of the mesh to redistribute resolution in the
physical domain.

\begin{figure}[htbp!]
\begin{minipage}{0.31\textwidth}
\centering
\underline{Reference domain: $\vec{X}, \mbf{u}_{X}, \mbfv{H}_{X}$}\\
\includegraphics[width=1.0\textwidth]{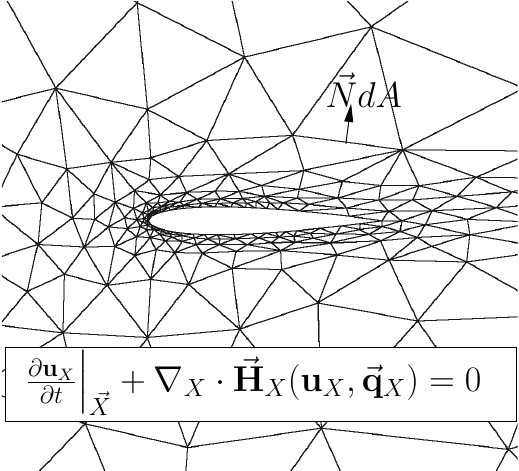}
\end{minipage}
\begin{minipage}{0.34\textwidth}
\centering
\underline{Mapping}
\includegraphics[width=1.0\textwidth]{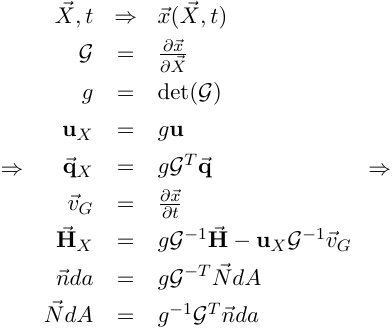}
\end{minipage}
\begin{minipage}{0.31\textwidth}
\centering
\underline{Physical domain: $\vec{x}, \mbf{u}, \mbfv{H}$}
\includegraphics[width=1.0\textwidth]{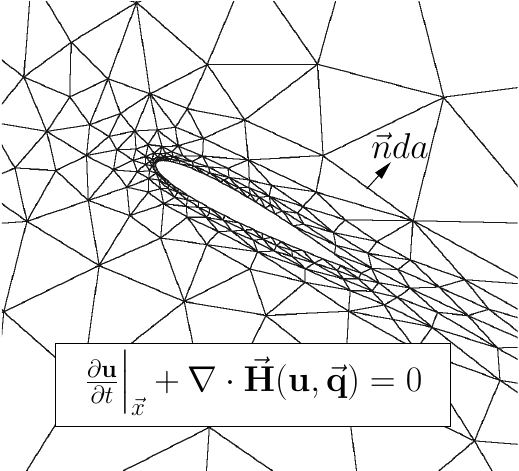}
\end{minipage}
\caption{\small \label{f:ALE:summary}Summary of the mapping between
  reference and physical domains. The equations are solved on the
  reference domain, which remains fixed for all time. When denoting
  reference-domain quantities, we use a subscript $X$.}
\end{figure}

The ALE method uses a map between the static reference domain and the
deforming physical domain and solves transformed equations on the
reference domain~\cite{Persson_Bonet_Peraire_2009}.  This
transformation is illustrated graphically in
Figure~\ref{f:ALE:summary}, and Table~\ref{t:ALE:defs} defines key
quantities.

\begin{table}[htbp!]
\small
\caption{\small \label{t:ALE:defs}Definitions of variables used in
  the ALE mapping. Bold indicates a state vector and an arrow
  indicates a spatial vector.}
\begin{minipage}{0.5\textwidth}
\begin{center}
\begin{tabular}{lcl}
$\vec{X}$ &\!=\!& reference-domain coordinates \\
$\mbf{u}_X$ &\!=\!& state on reference domain \\
$\mbfv{q}_X$ &\!=\!& gradient variable on reference domain \\
$\mbfv{H}_X$ &\!=\!& flux vector on reference domain \\
$dA$ &\!=\!& differential area on reference domain \\
$\vec{N}$ &\!=\!& normal vector on reference domain \\
$V$ &\!=\!& reference domain (static) \\
$\uG$ &\!=\!& mapping Jacobian matrix \\
$g$ &\!=\!& determinant of Jacobian matrix
\end{tabular}
\end{center}
\end{minipage}
\begin{minipage}{0.5\textwidth}
\begin{center}
\vspace{-.4cm}
\begin{tabular}{lcl}
$\vec{x}$ &\!=\!& physical-domain coordinates \\
$\mbf{u}$ &\!=\!& physical state\\
$\mbfv{q}$ &\!=\!& physical gradient variable \\
$\mbfv{H}$ &\!=\!& flux vector on physical domain \\
$da$ &\!=\!& differential area on physical domain\\
$\vec{n}$ &\!=\!& normal vector on physical domain \\
$v(t)$ &\!=\!& physical domain (dynamic) \\
$\vec{v}_G$ &\!=\!& grid velocity, $\partial \vec{x} / \partial t$ 
\end{tabular}
\end{center}
\end{minipage}
\end{table}

Using a general mapping, $\vec{x} = \vec{x}(\vec{X},t)$, the PDE on the
reference domain becomes
\be
\label{e:transformedPDE}
\left. \pp{\mbf{u}_X}{t}\right|_{\vec{X}} 
+ \nabla_X \cdot \mbfv{H}_X(\mbf{u}_X, \nabla_X \mbf{u}_X) &=& \mbf{0},
\ee
where $\mbf{u}_X = g \mbf{u}$, $\mbfv{H}_X = g \iuG \mbfv{H}
- \mbf{u}_X \iuG \vec{v}_G$, and $\nabla_{X}$ denotes the gradient
with respect to the reference coordinates.  The transformed flux,
$\mbfv{H}_X$, separates into inviscid and viscous contributions,
\be
\mbfv{H}_X = \mbfv{F}_X + \mbfv{G}_X, \qquad
\mbfv{F}_X = g \iuG \mbfv{F} - \mbf{u}_X \iuG \vec{v}_G, \qquad
\mbfv{G}_X = g \iuG \mbfv{G}.
\ee
\Eqn{e:transformedPDE} is the form to which the DG method is applied.
The mapping Jacobian determinant, $g$, might not be a polynomial in
$\vec{X}$, which leads to slight conservation errors that can be
mitigated with a geometric conservation law
(GCL)~\cite{Persson_Bonet_Peraire_2009, Kast_Fidkowski_2013}.  Such a
GCL is not used in this work as the conservation errors decrease with
higher-order approximation and adaptation~\cite{Kast_Fidkowski_2013}.

\section{Mesh motion algorithm for r-Adaptation}
\label{s:MeshMotion}

Mesh motion introduces additional error into the solution process comparing to a solve on a static mesh. For r-adaptation to be useful, the error introduced by mesh motion should be smaller than the scheme discretization error. 

The choice of the mesh motion algorithm for r-adaptation is dictated by considerations, 1) introducing as little error as possible and 2) handling universal motions, because r-adaptation needs to be flexible enough to handle general error distributions.

Mesh motion based on analytic functions can be made smooth and hence of low error due to mesh motion, yet it is limited in the types of motion that can be realized to control an arbitrary error distribution. On the other hand, mesh motion based on interpolation of nodal velocities is much more flexible in addressing general error distributions, though it is more difficult to implement and it introduces more errors arising from non-smooth features of the mapping. In this work we present implementations of both methods and compare their results.

\subsection{Analytic Function Based Mesh Motion}
\subsubsection{Mapping}

In standard applications of ALE, the mapping from reference to global
space is chosen to move or deform the geometry in a desired fashion.
In the present work, we consider mesh motions that increase or
decrease resolution in certain areas of the mesh, at certain targeted
times.  Such a mapping, categorized as contraction or dilation,
follows the following form:
\be
\label{e:map:general}
\vec{x} = \left(\vec{X} - \vec{X}_0 (t) \right) f(\vec{X}, t ) + \vec{X}_0 (t),
\ee
where $\vec{X}$ represents the reference-space coordinates,
$\vec{X}_0(t)$ represents the center of the contraction/dilation, and
$f(\vec{X}, t)$ is a function that dictates the magnitude of the
contraction or dilation.  We henceforth call $f$ the \emph{contraction
  function}, though specifically, $f < 1$ indicates a contraction, while $f
> 1$ indicates a dilation.  Limiting cases include $f = 1$, in which
$\vec{x} = \vec{X}$ (no motion), and $f = 0$, in which all of the mesh
points coalesce to $\vec{x} = \vec{X}_0$.

\begin{figure}[htbp!]
  \begin{center}
    {\includegraphics[width=0.6\textwidth]{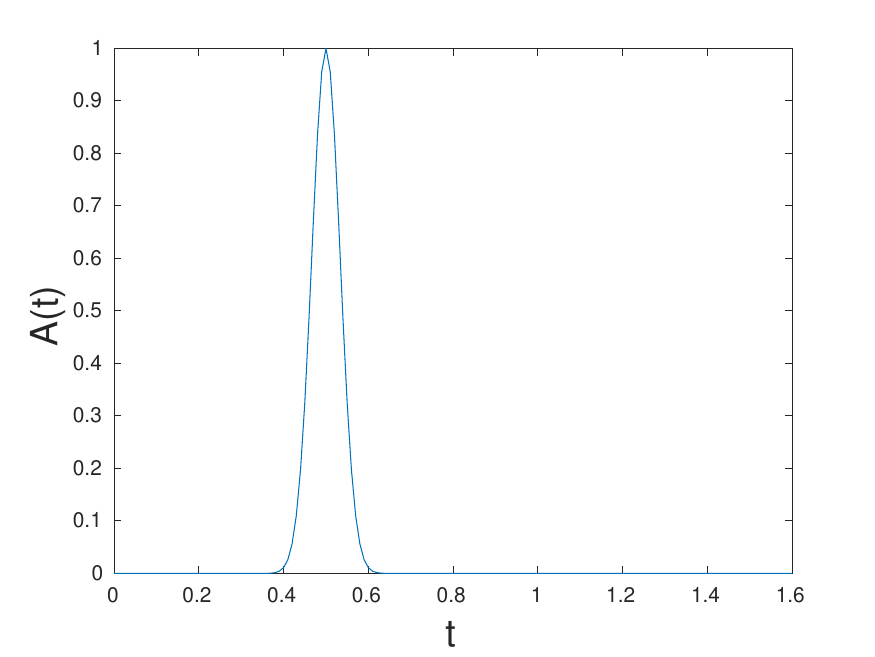}}
    \caption{\label{f:At} Sample temporal amplitude function for a
      contraction/dilation map.}
  \end{center}
\end{figure}

We note that the mapping in \Eqn{e:map:general} is only a
contraction/dilation locally near $\vec{X}_0$.  In the surrounding
region, the effect of the mapping is opposite, as a contraction near
one point causes stretching of the mesh (larger elements) further away
from the point, with the distance dependent on the form of $f(\vec{X},
t)$.  We choose the following parametrized form for the contraction
function,
\be
\label{e:map:f}
f(\vec{X}, t) &=& 1 - A(t) \exp \left[ - (\vec{X} - \vec{X}_0(t))^T \mbf{W}
  (\vec{X} - \vec{X}_0(t)) \right],
\ee
where $\mbf{W}$ is a $\dim \times \dim$ symmetric, positive-definite
matrix that encodes the stretching magnitudes and directions.
Specifically, the eigenvectors of $\mbf{W}$ give the direction of
stretching, whereas the eigenvalues relate to the stretching
magnitude.  To make the contraction active for only a certain time, we
choose a localized form of the contraction amplitude, $A(t)$,
\be
\label{e:map:A}
A(t) &=& A_0 \exp[-w(t-t_0)^2].
\ee
This is a Gaussian, illustrated in Figure~\ref{f:At}, with $w$ related
to the duration of the contraction (i.e. the width of the Gaussian), and
$t_0$ the time of peak deformation.
The amplitude $A_0$ is set based on user-defined maximum contraction
ratio, $g_0$, which is defined as the volume fraction of an element in
physical space relative to reference space.  A calculation of the
Jacobian of the mapping in \Eqn{e:map:f} reveals that the
corresponding choice of $A_0$ is $1-\sqrt{g_0}$.

\subsubsection{Superposition}
\label{s:Superposition}

\begin{figure}[htbp!]
  \begin{center}
    \subfigure[ Original static mesh]
    {\includegraphics[width=0.45\textwidth]{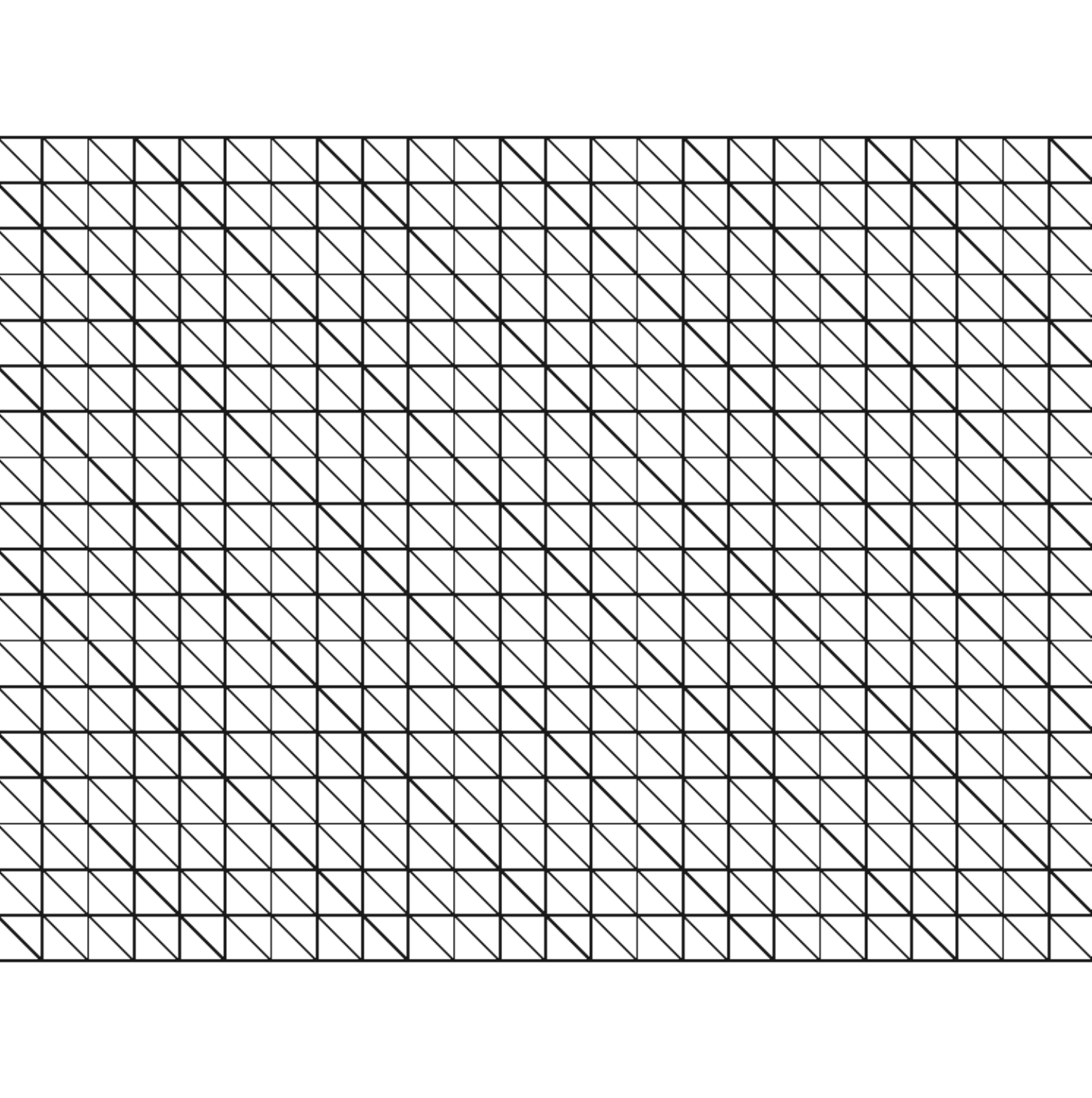}}
    \subfigure[Mesh with contractions, 3 contracting sources in effect at the same time and caused deformed boundaries]
    {\includegraphics[width=0.45\textwidth]{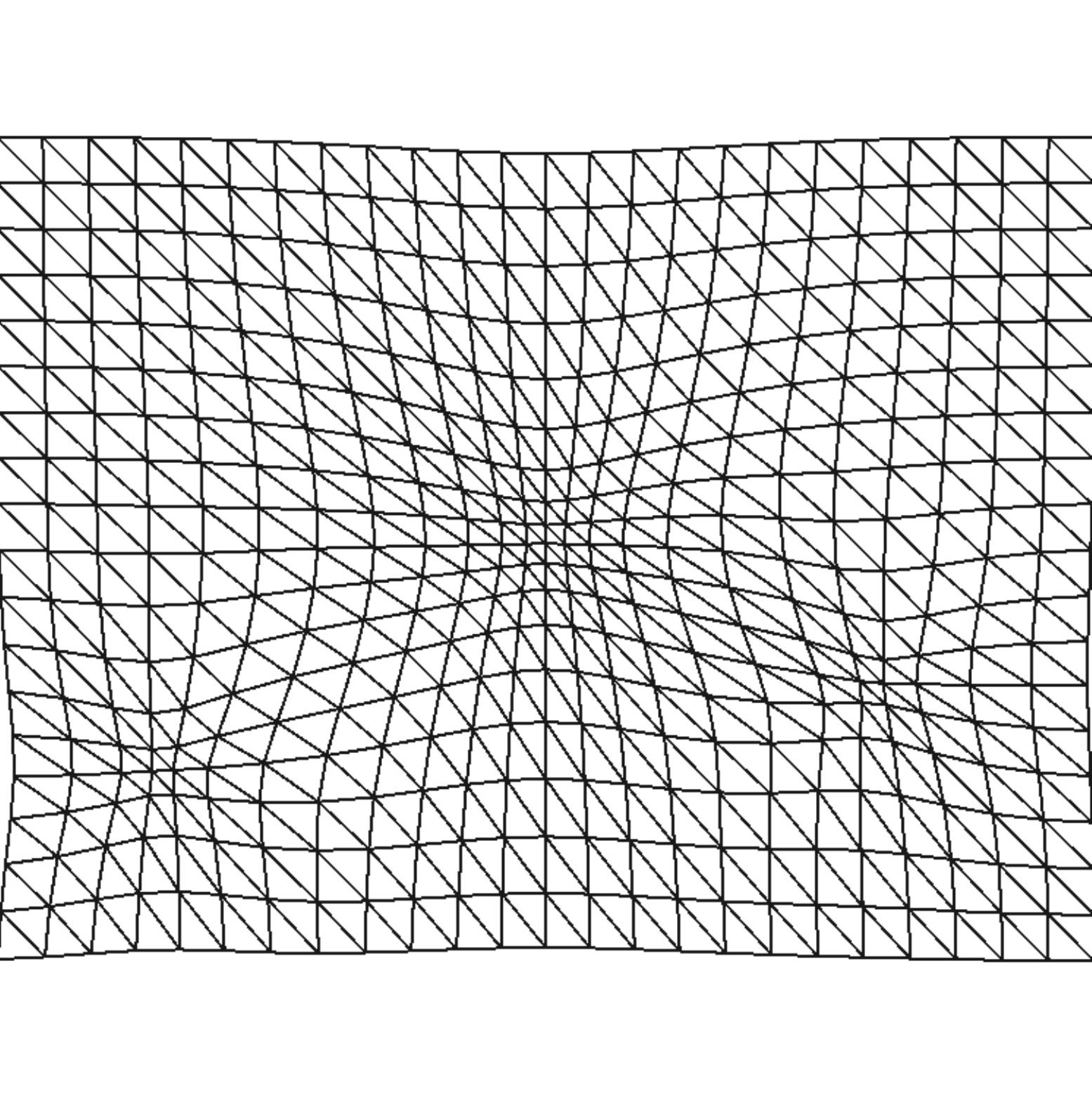}}
    \caption{\label{f:superpos}Effect of superimposed contractions
      without clipping on the computational domain.}
  \end{center}
\end{figure}

To handle multiple locations and times of large error, we superimpose
several contraction mappings, centered at locations of largest error.
When dealing with domains of finite extent, we have to take care not
to inadvertently alter the geometry under consideration when applying
the $r$-adaptation maps.  As the presented spatial function in
\Eqn{e:map:f} has global effect, we must clip its region of influence.
Otherwise we will observe deformation of the computational boundary,
as shown in Figure~\ref{f:superpos}.

To avoid this problem, we measure the wall distance, defined as the
distance to the closest wall, from each proposed contraction center,
$\vec{X}_0$, and use this wall distance to limit the stretching
magnitudes. Specifically, we clip the eigenvalues of $\mbf{W}$ in
\Eqn{e:map:f} so that the location of the closest wall corresponds to
a minimum of three standard deviations of the Gaussian contraction
function.

\subsection{Node-Interpolated Mesh Motion Based Mesh Motion for r-Adaptation}

In node-interpolated mesh motion (NIMM), the position and velocity of
each node is are degrees of freedom that can be used to design a
tailored mesh motion.  In contrast to analytic function based mesh
motion (AFBMM), NIMM does not rely on analytic functions and can hence
express more complex motions that are often necessary in
$r$-adaptation.

The NIMM approach to mesh motion is still based on the ALE framework,
which requires the mapped coordinates, nodal velocities, and mapping
Jacobians and determinant.  These are obtained in two steps: 1)
interpolation and 2) Jacobian $\underline{G}$ smoothing.

\subsubsection{Interpolation}
\label{ss:interpolation}

Interpolation refers to mapping mesh motion information from the mesh
nodes to element interiors.  This introduces an error that depends on
the order of interpolation: for example, a second order error will be
introduced when using linear interpolation.

The ALE formulation requires six geometric properties: physical
coordinates $\vec{x}$, velocities $\vec{v}$, mapping Jacobian
$\underline{G}$, Jacobian determinant $g$, Jacobian derivatives
$\partial G/ \partial \vec{x}$ and $\partial G/ \partial t$. Two of
these, in our case $\vec{x}$ and $\vec{v}$, can be prescribed. With
$\vec{x}$ and $\vec{v}$ information, $\underline{G} = \frac{\partial
  \vec{x} } { \partial \vec{\xi}} \times \left( \frac{\partial
  \vec{X}}{ \partial \vec{\xi}} \right)^{-1}$ and $g =
\det{\underline{G}}$. Lastly, $\partial \underline{G}/ \partial \vec{X}$ and
$\partial \underline{G}/ \partial t$ are zero within an element because the
prescribed velocity $\vec{v}$ is constant, which results in zero
second-order derivatives with respect to $\vec{x}$.

\begin{figure}[htbp!]
  \begin{center}
    {\includegraphics[width=0.5\textwidth]{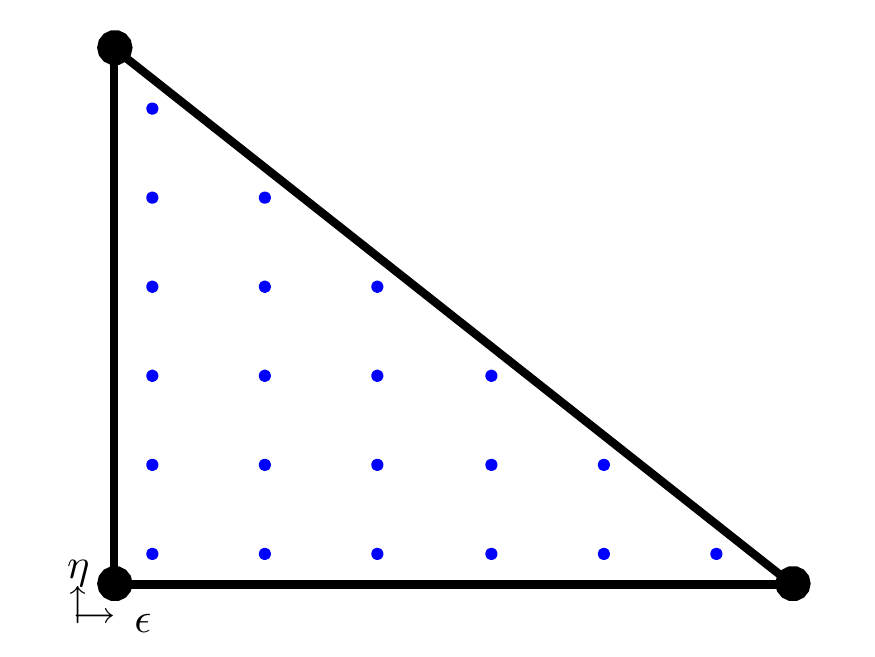}}
    \caption{\label{f:Interpolation} Interpolation in a $2D$ reference
      space, $(\xi, \eta)$. Black dots represent linear Lagrange basis
      function nodes, which are used to interpolate ALE information
      from the nodes to any other points (blue dots) inside an element
      or on its edges.}
  \end{center}
\end{figure}

$\vec{v}$ and $\vec{x}$ are prescribed at mesh nodes (vertices). For
any other points where no information was provided, we calculate the
information required for ALE through interpolation as explained in
Figure~\ref{f:Interpolation}, with the example of a $2D$ triangular
reference element.  This interpolation is used to obtain $\vec{x}$,
$\vec{v}$, and $\underline{G}$ inside the element.  The Jacobian
determinant, $g$, is computed from the interpolated Jacobian: $g = \det
\underline{G}$.

\subsubsection{Jacobian smoothing}

As a result of the linear interpolation of coordinates from vertices
to the interior of the element, the reference-to-global mapping
Jacobian matrix $\underline{G}$ is constant within each element.  For
general mesh motion, the discontinuous representation of
$\underline{G}$ across elements causes errors that pollute the results
and destroy the high-order accuracy of the method.  We reduce this
error by smoothing $\underline{G}$ to create a piecewise-linear,
continuous representation.

The Jacobian is smoothed by first averaging the matrix from elements
to nodes: $\underline{G}$ at each node is set equal to the average of
$\underline{G}$ over the adjacent elements.  The Jacobian is then
interpolated linearly back to the element interiors to provide the
desired piecewise-linear representation.

As an example of the effect of smoothing, we consider a scalar
advection simulation.  The primal initial condition is a constant box
function that is nonzero in a region defined by four vertices, $[0.5
  \ 0.5]$, $[1.5 \ 0.5]$, $[1.5 \ 1.5]$ and $[0.5 \ 1.5]$.  This
scalar initial condition advects through the computational domain at a
velocity $\vec{a} = [2.0 \ \ 0.1]$, for time $t= 1.0$ with a
prescribed sinusoidal mesh motion,
\begin{equation}
\label{e:PFS}
\begin{matrix}
x_0 &=& X_0 + A_x \sin (2 \pi x_0/X_0)\sin (2\pi x_1 / X_1)\sin(2 \pi t/t_0) \\
x_1 &=& X_1 + A_y \sin (2 \pi x_0/X_0)\sin (2\pi x_1 / X_1)\sin(4 \pi t/t_0)
\end{matrix}
\end{equation}
where, $X_i$ are reference-space coordinates and $x_i$ are
physical-space coordinates, $A_x = 0.3$, $A_y = 0.2$ and $t_0 = 1.0$,
and the computational domain is a $3 \ by \ 2$ rectangle. The output
is a boundary integral at the right boundary of the computational
domain measured at every time step.

The prescribed motion in Equation~\ref{e:PFS} is an analytic
expression, and hence we can run AFBMM: we treat the result as a
reference solution for the NIMM runs.  We perform an $L_2$ error
convergence study on NIMM with and without Jacobian smoothing. For the
refinement study, the $L_2$ error is defined as
\begin{equation}
L_2 = \dfrac{1}{N_t}\sqrt{\sum_{i=0}^{i=N_t} \left( U^{\textrm{analytic}}_i - U^{\textrm{NIMM}}_i \right)^2 },
\end{equation}
where $N_t$ is the total number of time steps.

\begin{figure}[H]
  \begin{center}
  \subfigure[Output evolution with time, first refinement cycle, element number = 96]
    {\includegraphics[width=0.45\textwidth]{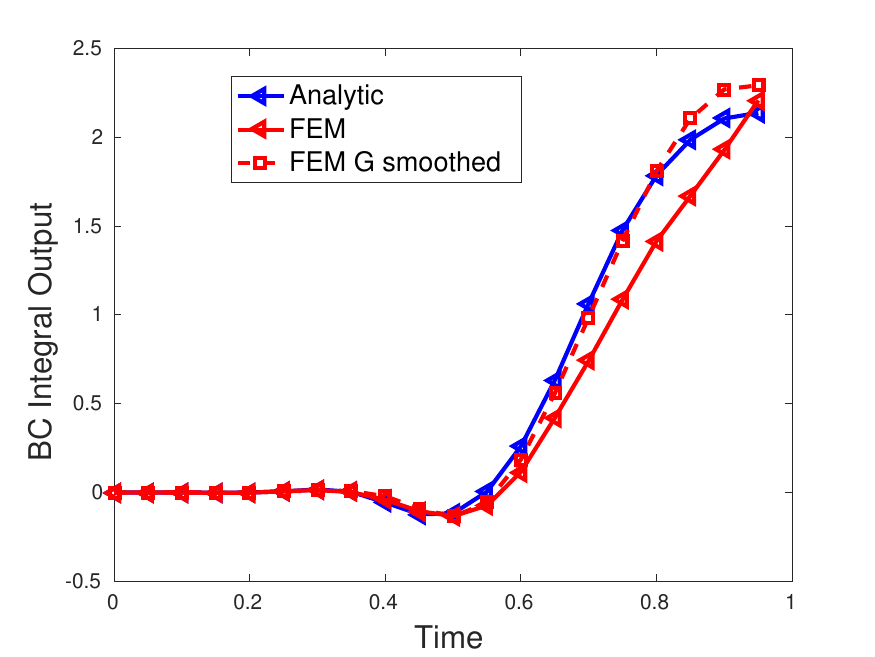}}
  \subfigure[Output evolution with time, fourth refinement cycle, element number = 1536]
    {\includegraphics[width=0.45\textwidth]{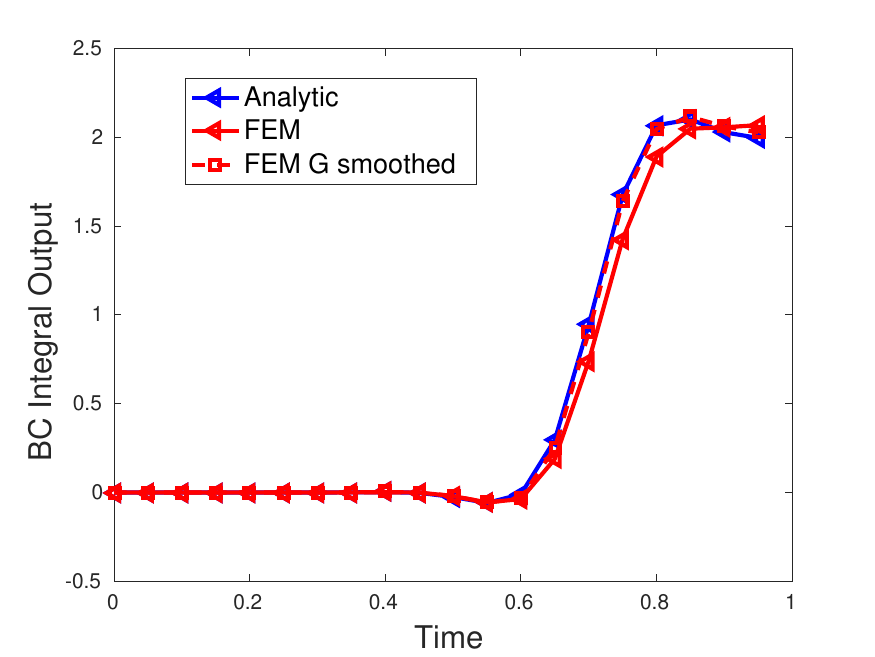}}
    \subfigure[Refinement study,]
    {\includegraphics[width=0.5\textwidth]{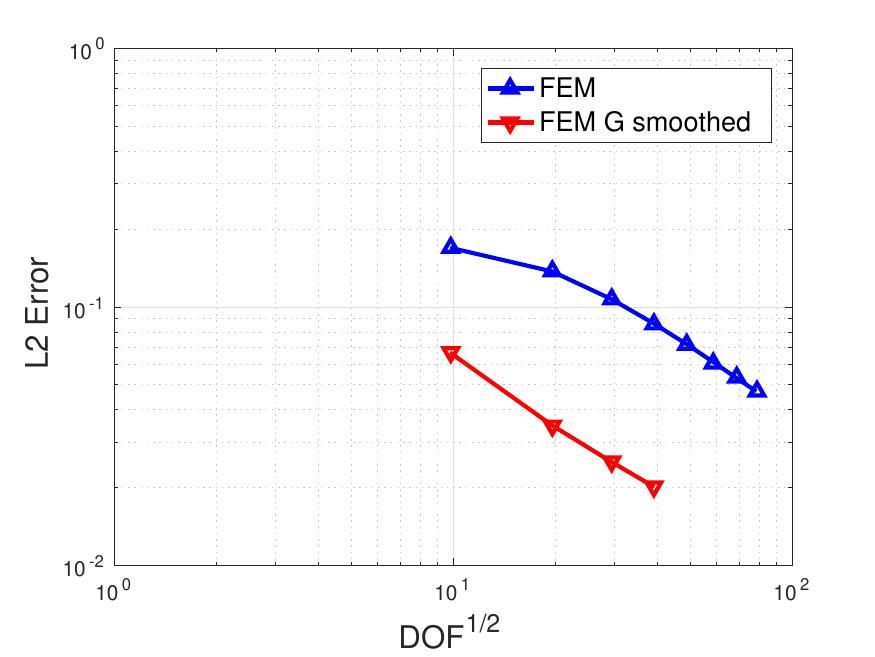}}
    \subfigure[Primal problem is a scalar advection problem, snapshot at t=0.45]
    {\includegraphics[width=0.4\textwidth]{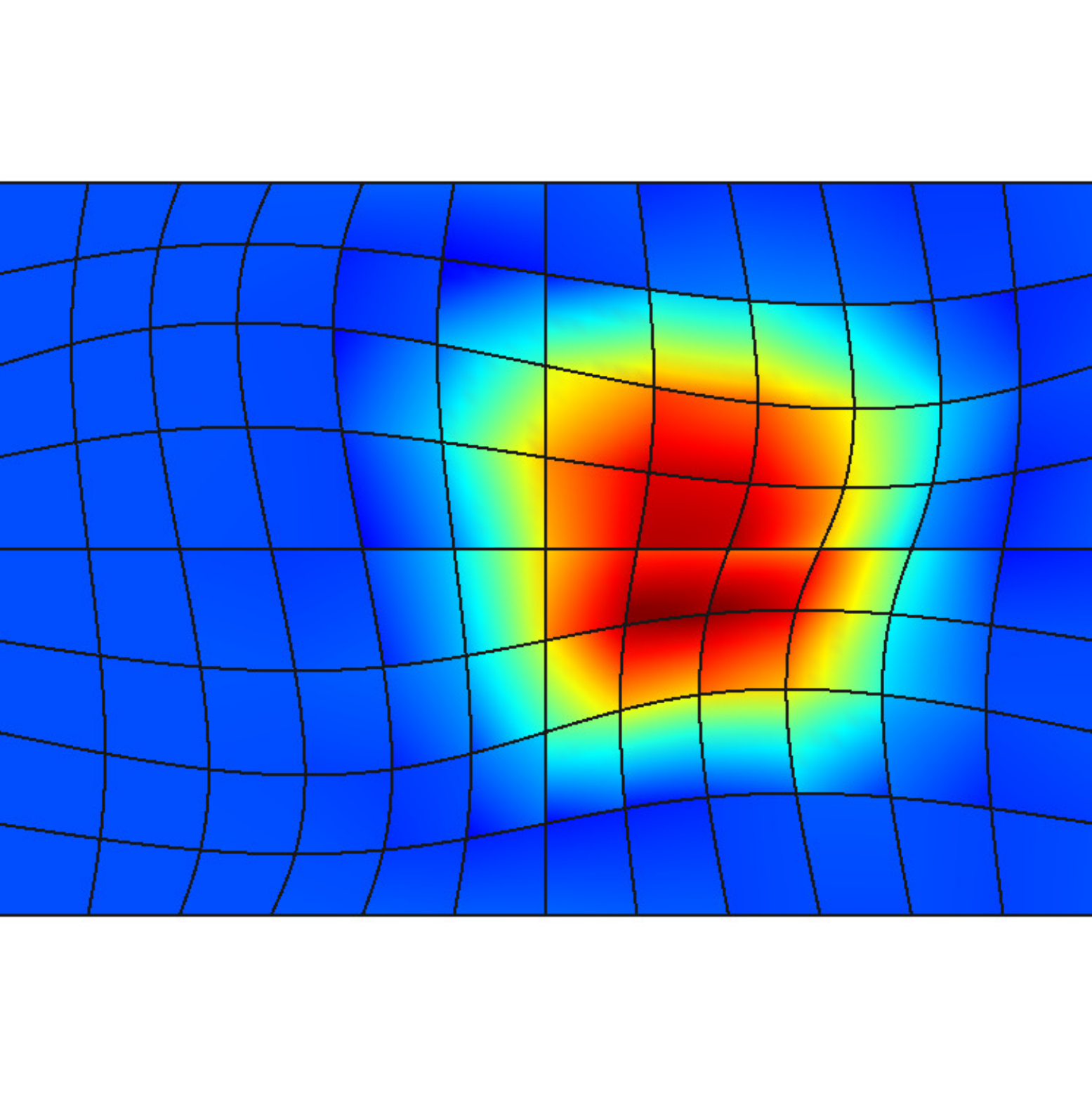}}
    \caption{\label{f:G_Smoothing} Error reduction through a smoother nodal $\underline{G}$ values.}
  \end{center}
\end{figure}

Figure~\ref{f:G_Smoothing} (a) and (b), shows output time histories
for both runs, using two different meshes.  The output of interest in
this case is the integral of the state on the right boundary of the
domain.  We see that with Jacobian smoothing, NIMM approximates the
solution better throughout the whole time history.

Figure~\ref{f:G_Smoothing} (c) shows the $L_2$ error convergence study
with mesh refinement.  We see that Jacobian smoothing significantly
reduces the $l_2$ error, though the convergence rate is not affected.
In subsequent runs we by default employ Jacobian smoothing.

\section{Error Estimation and Adaptation}
\label{s:ErrEstAdapt}

\subsection{Error Estimation}

An adjoint solution allows us to estimate the numerical error in the
corresponding output of interest, $\bar{J}$, through the
adjoint-weighted residual~\cite{Becker_Rannacher_2001,
  Fidkowski_Darmofal_2011}.  The equation governing the discrete
unsteady adjoint is obtained by linearizing the residual and output
and solving a transposed system backwards in time.  To estimate the
error, we use this adjoint to weight the unsteady residuals obtained
by injecting the primal solution into a finer space, both spatially
and temporally.

Denote by $\mbf{U}_H(t)$ the approximate primal solution obtained from
a chosen time integration method and time step size.  To estimate the
numerical error in $\mbf{U}_H(t)$, we solve for the adjoint on a
discretization space that is refined in both space and time. For the
present study, we use a unit order increment in both space and time to
obtain this \emph{fine space}, denoted by subscript $h$.  The
resulting final form of the error estimate is
\be
\label{e:dJh}
\delta \bar{J} \approx - \int_0^T \sbf{\Psi}_h^T \bar{\mbf{R}}_h(\mbf{U}_h^H) \, dt,
\ee
where $\mbf{U}_h^H$ is the injection of the primal from space $H$ to
space $h$.  The integral in \Eqn{e:dJh} is a summation of integrals
over time intervals, each performed with appropriate quadrature.

The output error estimate in \Eqn{e:dJh} is separated into spatial and
temporal components by selectively refining the fine space only in
space or only in time~\cite{Fidkowski_2011}.  This separation then
drives the decision of whether to refine in space or in time.

\subsection{Error Localization and Adaptation}

For $r$-adaptation instructed by analytic function based mesh motion,
we employ a simplified localization and adaptation procedure in which
a separate contraction mapping is created for every space-time element
in the top $f^{\textrm{adapt}} = 10\%$ fraction of elements with the
largest error.  The spatial centroid of each selected element serves
as the center of the contraction, $\vec{X}_0$.  The magnitude of the
contraction is set to be as large as possible, subject to the no-wall
motion constraint discussed in Section~\ref{s:Superposition}.  In
addition, we heuristically set $w$ in \Eqn{e:map:A} to produce a
temporal Gaussian function with standard deviation equal to two time
steps.

For node-interpolated $r$-adaptation, the adaptation is driven by a
spring analogy previously used for the Active Flux
method~\cite{Ding_Fidkowski_Roe_2016_SciTech}. The localized error
within each element is re-distributed onto element edges via
averaging, and we relate this error to the equilibrium length of a
spring on the edge.  The whole mesh is treated as a web of springs,
and a force balance is used to equidistribute the error.  At each time
step, we move nodes by balancing the forces inside the spring web,
where the force on an edge is given by
\begin{equation}
F = -K \times \left(L_{\textrm{edge length}} - L_{\textrm{edge-wise error}} \right)
\end{equation} 

The force balance process is enforced via several iterations during
each time step of the unsteady solve.  After mesh movement, the error
indicator information obtained from the previous adaptive iteration
will not be accurate, though after many adaptation iterations, the
variation in error indicators becomes smaller and the motion
converges.  Presently, a termination condition consists of a fixed
number of adaptation iterations.

\section{Results}
\label{s:Results}

\begin{figure}[htbp!]
  \begin{center}
  \subfigure[Initial condition]  
    {\includegraphics[width=0.4\textwidth]{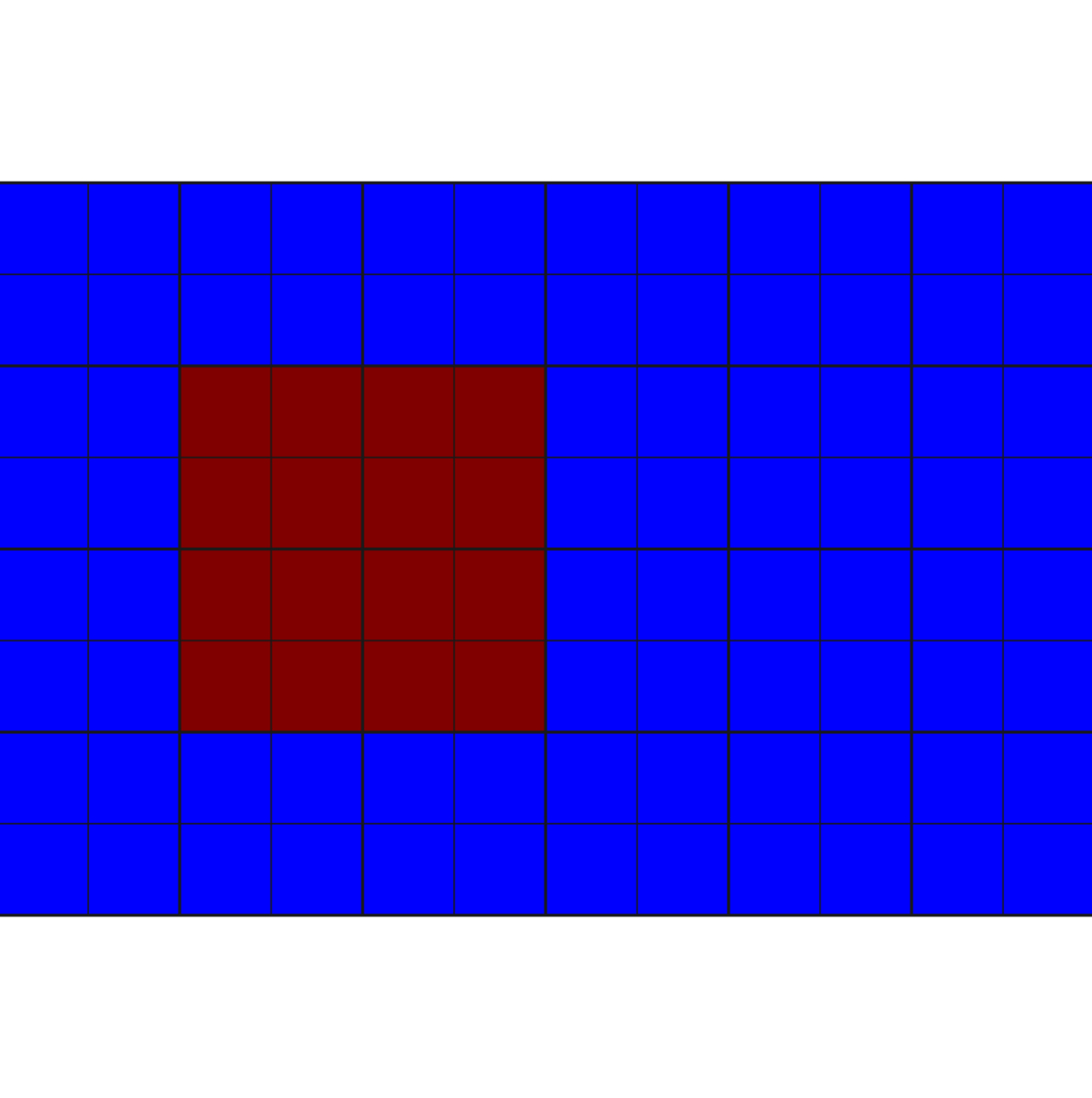}}
    \subfigure[Final time] 
    {\includegraphics[width=0.4\textwidth]{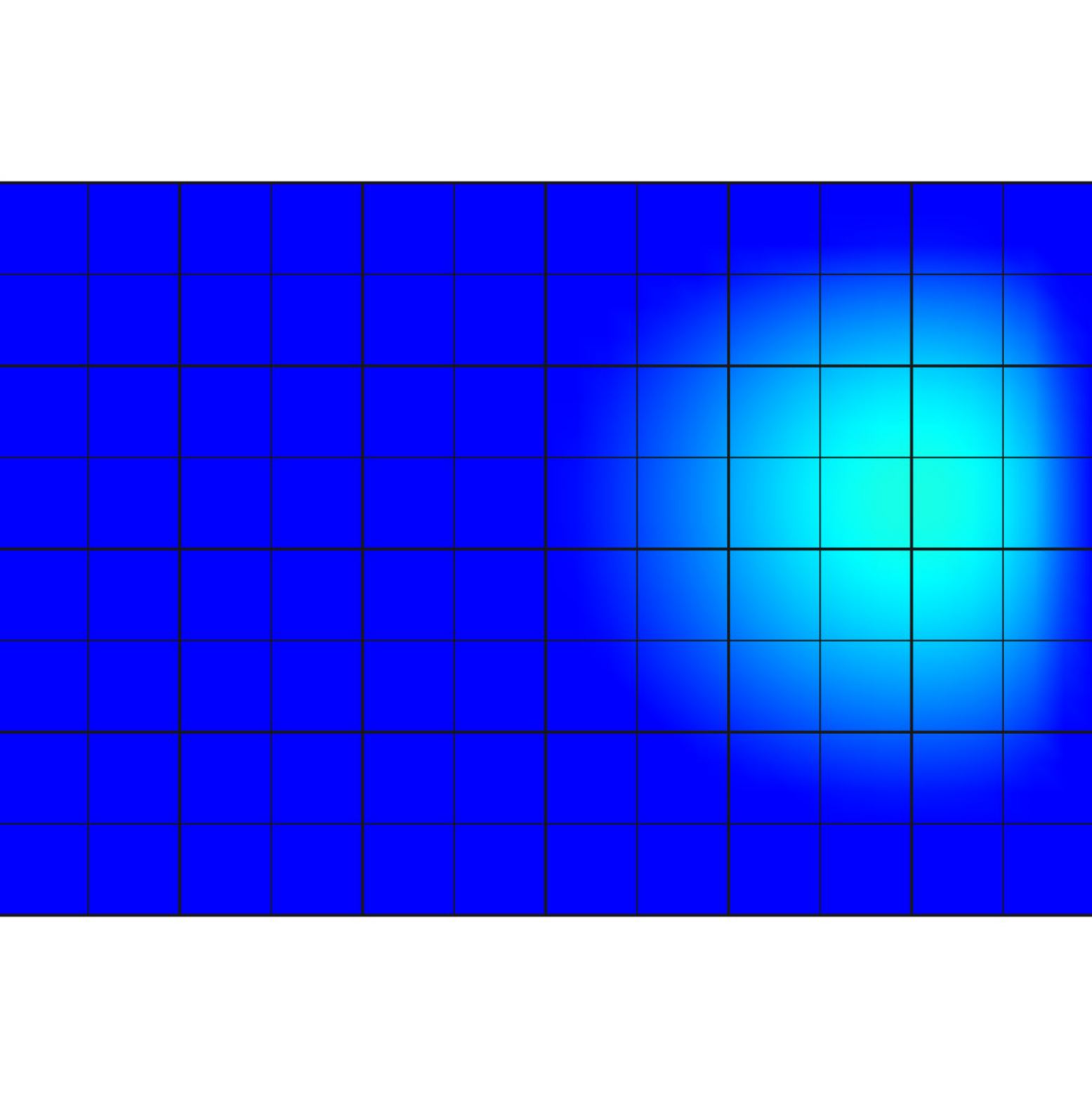}}
    \caption{\label{f:scalar:U}Initial condition and final-time primal
      solution of the scalar advection-diffusion problem. }
  \end{center}
\end{figure}

We consider a scalar advection-diffusion problem for the unknown
concentration $u$, with advection velocity $\vec{V} = [1,0.1]$,
$\textrm{viscosity} = 1.0$ and homogeneous Dirichlet boundary
conditions.  The domain is a rectangle, and the initial condition is a
zero distribution of the state throughout the domain, with the
exception of a square region on the left portion, where $u=1$.
Figure~\ref{f:scalar:U} shows this initial condition, as well as the
solution at the final time.

The spatial domain is discretized with quadrilaterals in reference
space, and the order of approximation is $p_{\textrm{spatial}}=1$.
The total simulation time is $t_{\textrm{total}} = 1.6$. The problem
is solved using DG-in-time with 20 time steps of order
$p_{\textrm{temporal}}=1$ initially. $r$-adaptation may generate
smaller elements and result in additional time steps, as determined by
the space-time adaptation algorithm. The output of interest is a
boundary integral of the state on the right-hand side boundary at the
final time.

\begin{figure}[htbp!]
  \begin{center}
  \subfigure[AFBMM, snapshot at $t=0.88$.  Several contraction sources are placed to redistribute the mesh resolution.]
    {\includegraphics[width=0.4\textwidth]{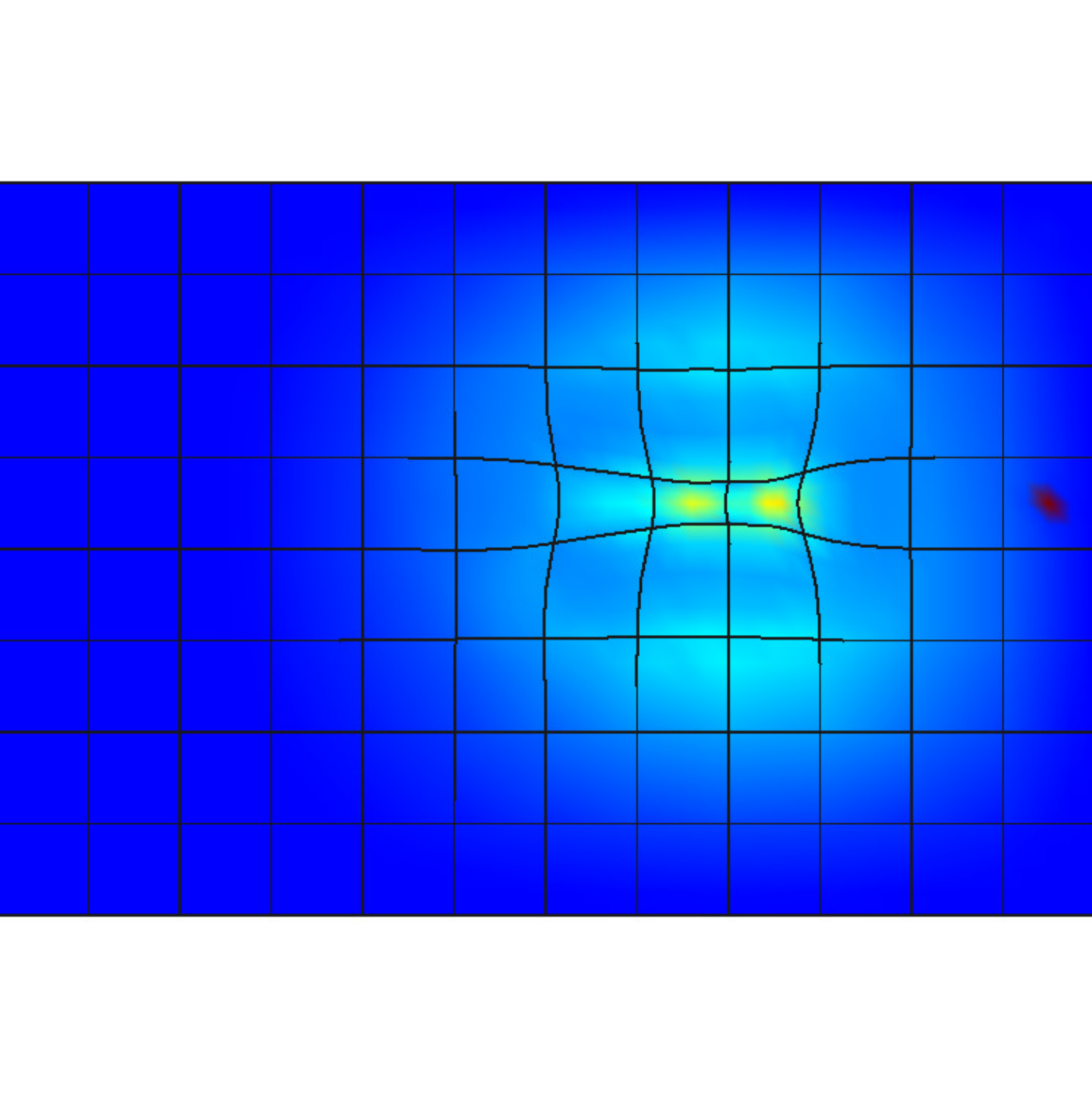}}
\subfigure[NIMM, snapshot at $t=0.88$.  The mesh is mildly contracted near the center of the scalar profile and a contracting wave that propagates through the domain is observed in the animation.]    
    {\includegraphics[width=0.4\textwidth]{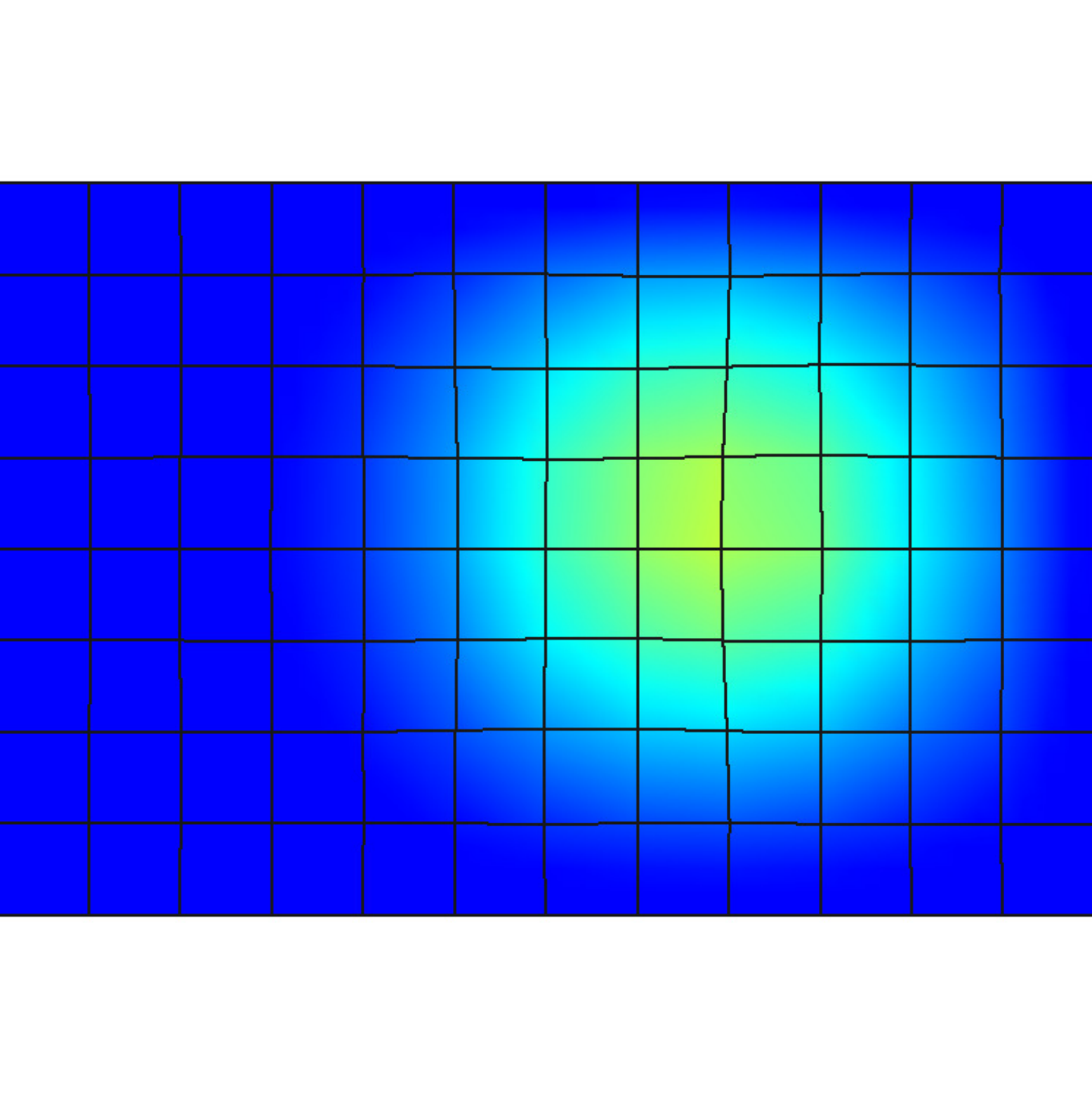}}
    \caption{\label{f:scalar1:mesh} Snapshot of AFMM and NIMM at
      $t=0.88$. AFBMM tends to pick out elements with the highest
      error and places contraction sources on these elements.  On the
      other hand, NIMM motion deforms the mesh in a more
      uniform/global fashion. }
  \end{center}
\end{figure}

\begin{figure}[htbp!]
  \begin{center}
  \subfigure[AFBMM, snapshot at $t=1.6$.  One contraction function is placed around the element with the highest error.]
    {\includegraphics[width=0.4\textwidth]{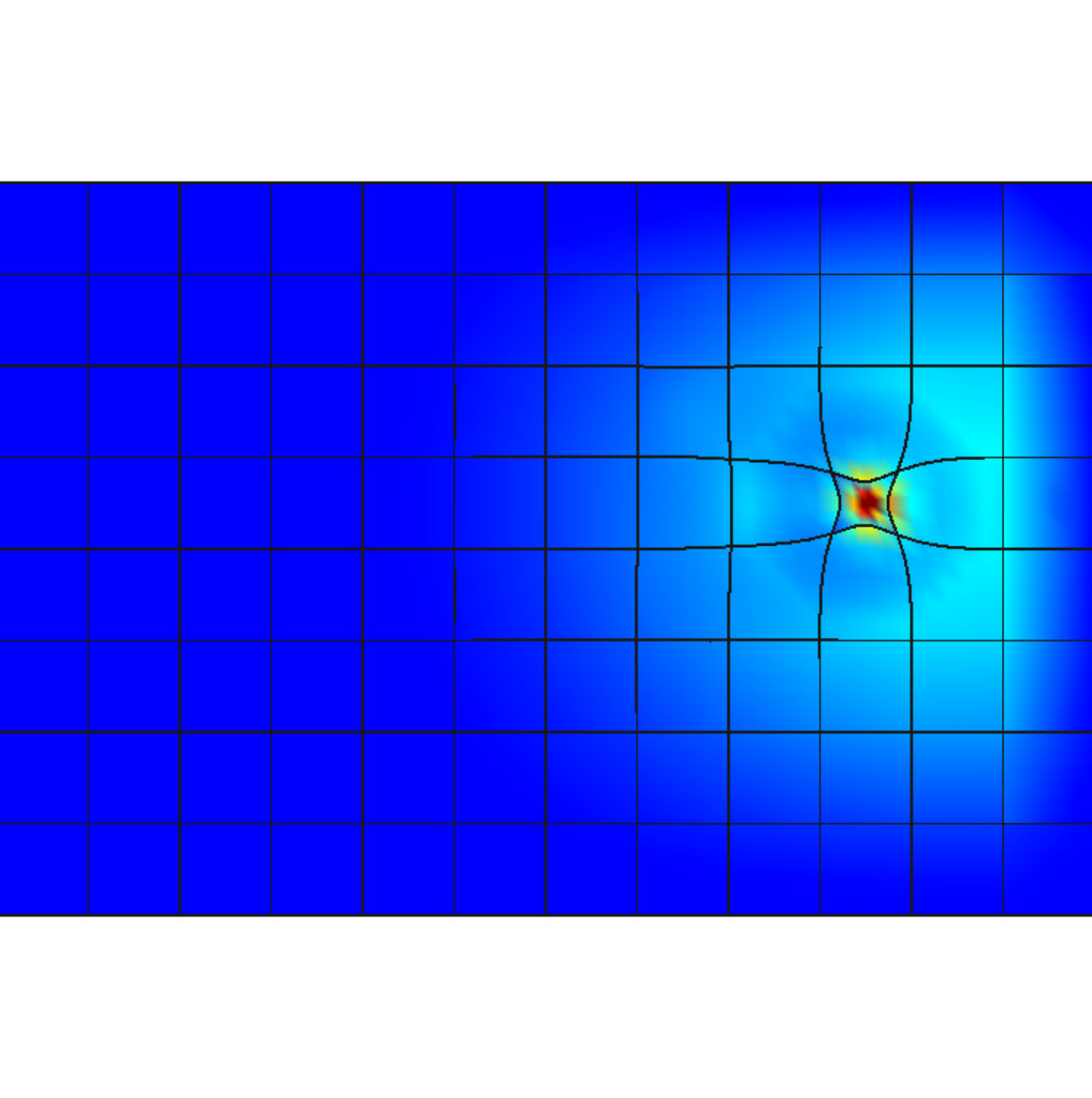}}
\subfigure[NIMM, snapshot at $t=1.6$.  Elements near the right boundary are warped by NIMM.]    
    {\includegraphics[width=0.4\textwidth]{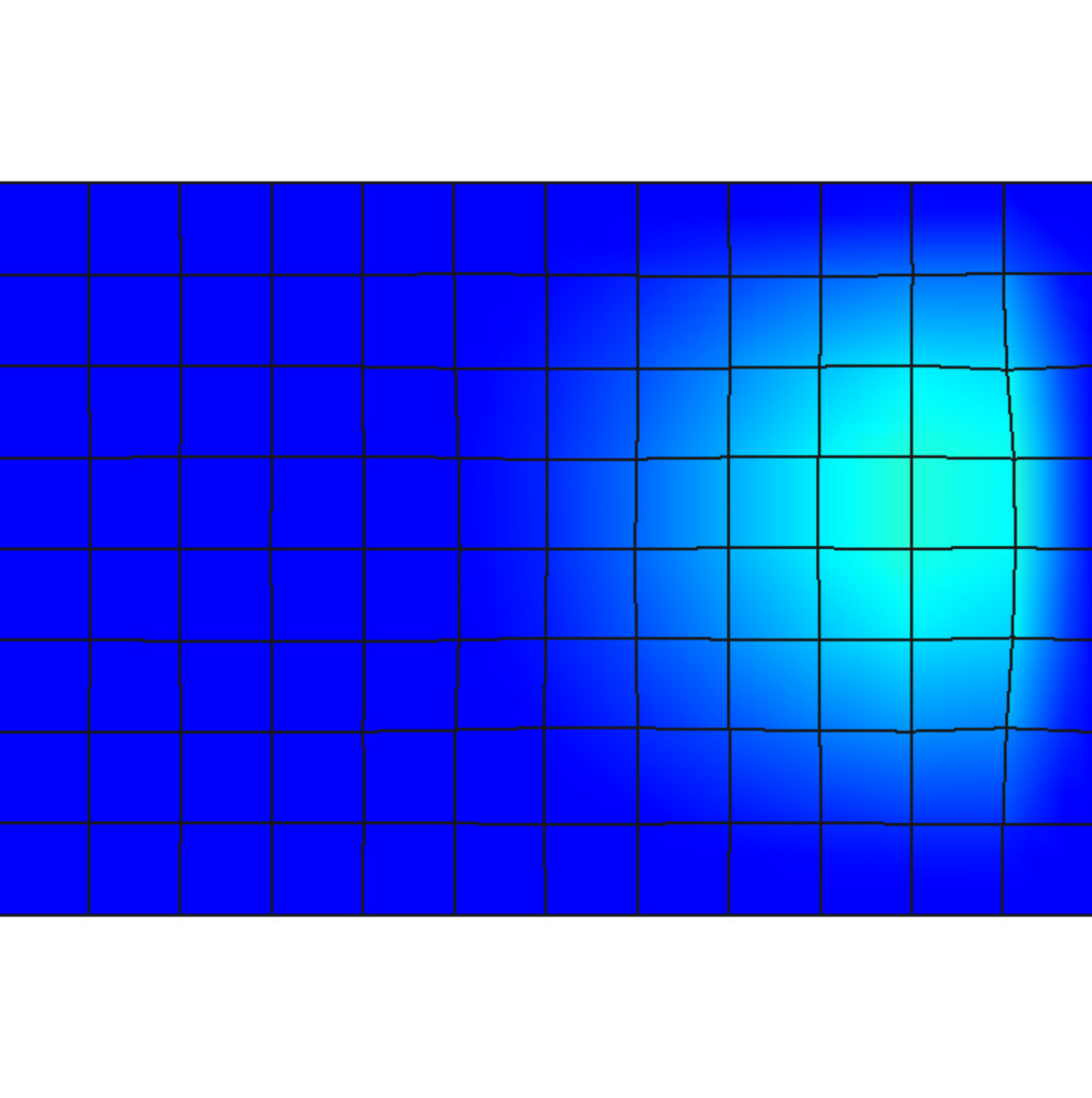}}
    \caption{\label{f:scalar2:mesh} Snapshot of AFMM and NIMM at $t=1.6$. }
  \end{center}
\end{figure}

We apply the output-based error estimation procedure to this problem
to identify the localized elemental error. We then use the space-time
indicators to drive the proposed $r$-adaptation strategy.
Figure~\ref{f:scalar1:mesh} and Figure~\ref{f:scalar2:mesh} show the
resulting mesh at $t=0.88$ and $t=1.6$ respectively in the
simulation. The contractions of the mesh near the output measurement
for both cases are clearly evident.

Figure~\ref{f:scalar1:mesh} shows that AFBMM tends to locally alternate
mesh resolution while NIMM tends to re-distribute mesh resolution
globally. Similarly, Figure~\ref{f:scalar2:mesh} displays the same
observation, where AFBMM picks the single element with the largest
error to place a contraction source, while NIMM shrinks the whole
column of elements at the right boundary of the computational domain
to achieve a more accurate right-hand-side boundary integral output.

For a quantitative comparison, we measure the error estimate without
mesh motion as $-1.03 \times 10^{-2}$.  After three iterations of
$r$-adaptation, i.e. using the no-motion error indicators to drive the
$r$ refinement procedure, the error estimate drops to $-1.31 \times
10^{-3}$ for AFBMM, which is almost an order of magnitude error
reduction.  The error estimate drops to $-6.04 \times 10^{-3}$ for
NIMM, which is around a 50\% error reduction.

\section{Conclusions}
\label{s:Conclusions}

In this paper, we have described a method for mesh adaptation using
$r$-refinement and presented results from an implementation in a
discontinuous Galerkin finite element method.  The method uses an
arbitrary Lagrangian-Eulerian framework for moving the mesh, with two
different mesh movement algorithm, AFBMM and NIMM. Both methods show
positive results in dropping total error in the simulation, though the
NIMM method is expected to be more robust for arbitrary error
indicator distributions.  In future work, three dimensional cases and
complicated physics will be considered.

\bibliography{main-static}
\bibliographystyle{myaiaa}

\end{document}